\documentclass[a4paper,11pt]{article}
\usepackage{graphicx}
\usepackage[space]{grffile}
\usepackage{latexsym}
\usepackage{textcomp}
\usepackage[normalem]{ulem}
\usepackage{colortbl}
\usepackage{amsfonts,amsmath,amssymb}
\usepackage{natbib}
\usepackage[hidelinks]{hyperref}
\usepackage{subcaption}
\usepackage{lineno}
\usepackage{etoolbox}
\makeatletter
\usepackage{authblk}
\usepackage[utf8]{inputenc}
\usepackage[english]{babel}
\usepackage[top=0.8in, bottom=0.8in, left=0.8in, right=0.8in]{geometry}
\usepackage{float}

\title{Classification and Structure of Synoptic Systems During the Indian Northeast Monsoon}
\author[1]{Shrutee Jalan}
\author[1,2]{Jai Sukhatme}
\author[1,2]{Ashwin K Seshadri}
\affil[1]{Divecha Centre for Climate Change, Indian Institute of Science, Bengaluru, India}
\affil[2]{Centre for Atmospheric and Oceanic Sciences, Indian Institute of Science, Bengaluru, India}

\date{}
\begin{document}
\maketitle
\begin{abstract}

\noindent Southern peninsular India receives a substantial fraction of its rainfall from the Northeast Monsoon (NEM), with synoptic disturbances contributing nearly 50–60\% of the seasonal total. Here, we develop a climatology of NEM synoptic disturbances and examine their genesis, vertical and horizontal structure, precipitation, and dynamical balances. The disturbances separate into two statistically distinct populations in moisture–vorticity space, indicating two preferred dynamical regimes rather than a single unimodal range of system strengths. Both populations show their earliest coherent vorticity signatures in the middle to upper-middle troposphere and form in regions of enhanced column moist static energy and background vorticity. Thereafter, however, their evolution diverges. Strong systems are associated with large column moist static energy (MSE) and vorticity, develop into deep vertically coherent vortices, and exhibit tight collocation among moisture, convergence, convection, and precipitation. These systems have Rossby numbers exceeding unity, relatively large modified Burger numbers, and they satisfy weak temperature gradient (WTG) balance. In contrast, weak systems have lower MSE and vorticity, typically smaller Rossby numbers, and remain confined to the middle troposphere. Moreover, their moisture anomalies are weakly coupled or out of phase with the circulation. Although moisture anomalies are comparable in the two types of systems, the weaker branch produces much less rainfall and is characterized by weaker precipitation-moisture sensitivity. These results show that NEM synoptic disturbances comprise two thermodynamically and dynamically distinct branches: a relatively dry, mid-level rotational branch and a moist, WTG-constrained vortex branch.



\end{abstract}

\makeatletter
\let\@makefnmark\relax
\makeatother
\footnotetext{All authors contributed equally to this work.}
\footnotetext{Corresponding author: Shrutee Jalan,  \href{mailto:shruteej@iisc.ac.in}{shruteejalan@iisc.ac.in}}


\section{Introduction}

Synoptic-scale disturbances are a ubiquitous feature of the tropical atmosphere and contribute significantly to regional rainfall and extreme weather events \citep{gray1968global, carlson1969some, godbole1977composite, carr1977mid, davidson1987diagnostic, lau1990observed, takayabu19933, sobel1999development}. Owing to their prominent role in regulating rainfall, understanding their structure, evolution, and dynamics has long been an important theme of tropical meteorology. 

\noindent Over the Indian region, such disturbances are most often observed during the Southwest Monsoon (SWM), which contributes nearly 70\% of the annual rainfall over India, with synoptic-scale disturbances accounting for about 60\% of the SWM seasonal precipitation \citep{hurley2015global, hunt2019relationship}. Consequently, considerable effort has been devoted toward understanding the formation, development, and propagation of SWM synoptic disturbances. These monsoon synoptic disturbances exhibit several distinct structural forms. The best-studied of these are monsoon low-pressure systems (LPSs), which typically exhibit a vertically coherent structure characterised by strong low-level vorticity and wind maxima, and a deep top-heavy potential vorticity (PV) structure \citep{stano2002hydrometeor, hurley2015global, hunt2016structure, murthy2020quasigeostrophic}. Mid-tropospheric cyclones (MTCs) represent another category of monsoon synoptic systems. In contrast to LPSs, MTCs are characterised by mid-level maxima in vorticity and PV and often exhibit a westward tilt with height. They are also frequently observed to form in conjunction with monsoon LPSs \citep{choudhury2018phenomenological,   kushwaha_2020, kushwaha_2024}. A third category comprises monsoon onset vortices (MOVs), which are structurally similar to LPSs and are typically associated with the onset phase of the Indian summer monsoon \citep{krishnamurti1981onset, krishnakumar1993linear, dhavale2025structure}. 

\noindent As for their propagation, synoptic systems in the northern hemisphere generally move northwestward during their lifetime, and several mechanisms have been proposed to explain this motion, including vortex–topography interactions \citep{hunt2016movement}, advection by the background flow combined with beta drift \citep{boos2015adiabatic}, westward propagation driven by asymmetric rainfall and diabatic heating \citep{chen2005westward}, and moisture–convection feedbacks that enable self-propagation through the generation of vorticity ahead of the system \citep{adames2018interactions}.

\noindent With respect to their formation mechanisms, early theories interpreted monsoonal synoptic disturbances as the product of dry barotropic and baroclinic instabilities \citep{shukla1977barotropic, goswami1980role, keshavamurty1978some, rajamani1985energetics, satyan1981stability, lindzen1983absolute, mishra2018evolution,  saha1983baroclinic, mishra1980role, rajamani1989some, mak1975monsoonal, diaz2019barotropic}, motivated by the observation that the mean monsoonal state satisfies the classical necessary conditions for both instabilities \citep{charney1962stability, kuo1949dynamic, kuo1978two}. Recognising the importance of diabatic heating, these instability frameworks have been extended by incorporating the effects of cumulus convection \citep{tn1975study, tn1976study, moorthi1985baroclinic, kasture1993model, mak1983moist, krishnakumar1992moist, krishnamurti2013impacts}. However, the applicability of moist baroclinic instability to monsoon depressions has been questioned, as these systems lack the characteristic vertical tilt against background shear that is expected of baroclinic disturbances \citep{cohen2016perspectives, adames2021interactions}. More recent studies instead emphasise the explicit role of moisture and moist dynamical processes in governing the evolution and propagation of monsoonal synoptic systems \citep{diaz2019monsoon, adames2018interactions, diaz2021evolution, suhas2023monsoon, chen2024reexamination, luo2023barotropic, mayta2024stirring, chaudhri2024moist}. Common to all these mechanisms is a spatially varying background state, whether through wind shear or moisture.  

\noindent In contrast, a separate class of instabilities can arise without requiring background gradients, through the destabilisation of a homogeneous basic state in radiative–convective equilibrium (RCE). Radiative–convective instability (RCI), for example, arises when radiative feedbacks involving clouds and water vapour destabilise the column MSE, leading to the spontaneous growth and aggregation of convection \citep{emanuel_2014, raymond_2000, arnold_2015}. RCI has been investigated extensively in idealised simulations of cyclonic systems \citep{muller_2018, davis_2015, carstens_2020}, and recent observational evidence provides support for the operation of radiative–convective feedbacks in the tropical synoptic and intraseasonal variability \citep{bao_2025, mayta2025thermodynamic}. Stratiform instability provides another example of an instability that can arise in an RCE state through coupling between convection and the second-baroclinic mode of heating \citep{mapes_2000, kuang_2008}. A rotational analogue, called rotational stratiform instability, has also been proposed as a conceptual framework for the growth of African easterly waves \citep{russell_2020_ins}. However, neither has been systematically explored as a potential instability pathway, either independently or in combination with the established dynamical mechanisms governing monsoonal synoptic disturbances. Despite advances, a unified framework for understanding the dynamical and thermodynamic pathways governing their formation and evolution remains elusive.

\begin{figure}
\begin{center}
  \includegraphics[width=0.4\linewidth]{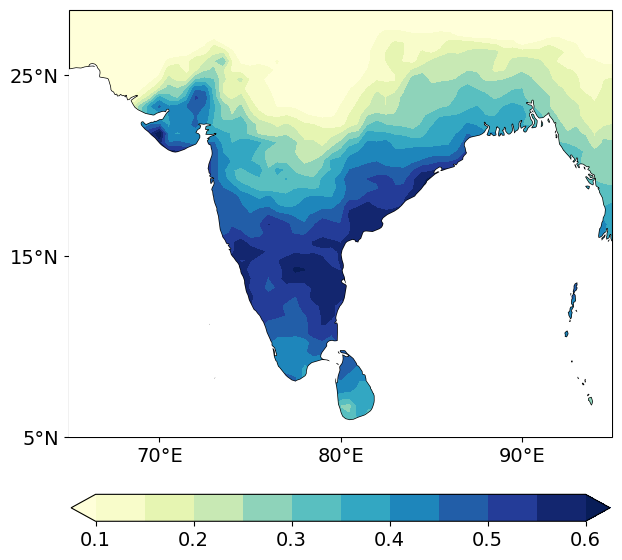}
  \caption{Fraction of total October-January (Northeast Monsoon) rainfall attributed to tracked synoptic disturbances, based on ERA5 reanalysis over 1998-2020. Values approach 0.6 over the southeastern peninsula and Sri Lanka, indicating the dominant synoptic contribution to NEM rainfall in these regions.}
  \label{fig1}
  \end{center}
\end{figure}

\noindent Most of these studies, moreover, have focused on synoptic systems during the SWM, while comparatively little attention has been devoted to analogous disturbances during the Northeast Monsoon (NEM). The NEM, which spans October to January over South Asia, is particularly important for rainfall over the southern Indian peninsula, and contributes approximately 11\% of the annual rainfall over India. Over parts of southern India, these synoptic systems produce more than half of the seasonal rainfall total (Figure~\ref{fig1}).  Moreover, despite its smaller contribution to the total Indian rainfall compared to the Southwest Monsoon, the NEM is associated with frequent extreme weather events, including heavy rainfall, strong winds, and flooding, particularly along the southeastern coast of India and Sri Lanka \citep{shahi2023increase, sanap2019heavy}. Many of these extreme weather events are linked to synoptic-scale disturbances forming over the Bay of Bengal (BoB), which serves as a hotspot for tropical disturbances and cyclogenesis during the NEM season \citep{boyaj2018chennai, chakraborty2016synoptic, krishnamurthy2018causes, balaguru2014increase, jan201617}. 

\noindent Research on NEM rainfall has mainly focused on understanding its links to large-scale climate drivers, including the El Niño Southern Oscillation (ENSO), the Indian Ocean Dipole (IOD), and warming of the Bay of Bengal \citep{yadav2013emerging, kumar2007recent, geethalakshmi2009impact, sreekala2012northeast, prasanna2019northeast, prasanna2020diversity, singh2017north, yadav2012enso, zubair2006strengthening, kripalani2004northeast}. Future climate projections suggest that both the frequency and intensity of precipitation extremes may increase over much of southern peninsular India during the NEM \citep{rao2020future}. By comparison, the synoptic disturbances that directly produce much of the seasonal rainfall in this period have received considerably less attention. Although previous studies have examined aspects of their structure and variability \citep{balachandran1998some, suneetha2018easterly, phadtare2018role, phadtare2023influence, rajeevan2023northeast}, none have yet systematically characterised their genesis environment, structural diversity, propagation characteristics, and precipitation. Moreover, the NEM provides a natural setting for studying synoptic disturbances in a large-scale environment very different from that of the SWM. Following the seasonal reversal of the monsoon circulation, the NEM is established by easterly low-level flow and reversed meridional gradients of temperature and moisture over the northern Indian Ocean. Since the large-scale environment strongly influences tropical synoptic activity \citep{ditchek2016genesis, diaz2021evolution, emanuel2004tropical, chavas2025tropical}, it is important to examine how the markedly different NEM background state influences the genesis, structure, and evolution of synoptic disturbances.

\noindent In this context, the aim of this study is to develop a systematic characterisation of synoptic systems during the NEM. In this paper, we document the climatology, genesis environment, structure, and rainfall characteristics of these systems using an objective tracking algorithm \citep{kushwaha_2020}, and identify the distinct dynamical regimes that govern their evolution. We show that NEM synoptic disturbances separate into two distinct populations characterised by their moisture and vorticity characteristics. Because this classification is based on the coupled moisture-vorticity state rather than the level of the vorticity maximum, it cuts across the conventional LPS/MTC distinction and reveals two dynamically and thermodynamically distinct regimes. Specifically, we show that stronger systems closely satisfy the weak temperature gradient (WTG) approximation, with moisture, ascent, and precipitation collocated with a deep vortex, whereas the weaker systems depart from WTG balance, with moisture and convection displaced from a mid-tropospheric vortex. Since gravity-wave communication is rapid relative to propagation in both populations, the contrast in WTG balance is associated instead with their Rossby numbers, i.e., with how strongly planetary rotation constrains them, and is reflected in a modified Burger number that combines the Rossby and Froude numbers. The stronger systems also produce more rainfall, which we relate to their greater sensitivity of precipitation to column moisture.  
The remainder of this paper is organised as follows. Section 2 describes the datasets and methodology used to identify and track NEM synoptic systems. Section 3 presents the genesis climatology and environment, introduces the moisture-vorticity classification, and compares the two populations with respect to WTG balance and nondimensional parameters. Section 4 compares their vertical and horizontal structure and pre-genesis evolution, and Section 5 examines precipitation in the two categories and its sensitivity to column moisture. Section 6 summarises the main findings and discusses their implications.

\section{Data and Methodology}

We use data from ERA5, the fifth-generation reanalysis by the European Centre for Medium-Range Weather Forecasts (ECMWF) \citep{hersbach2020era5} from 1998 to 2020. All variables are regridded to a spatial resolution of 0.5$^\circ \times$ 0.5$^\circ$ and sampled every 6 hours. The tracking algorithm uses sixteen pressure levels. For the subsequent analysis, the vertical resolution is fixed at a resolution of 50 hPa from 100 hPa to 1000 hPa. 

\noindent Tracks for synoptic systems are generated using a tracking algorithm \citep{kushwaha_2020} applied to the ERA5 reanalysis dataset. The detection and tracking process is as follows:
\begin{enumerate}
    \item {System Identification}:
\begin{itemize}
\item Detection of Centres: System centres are identified as local minima of the 600 hPa geopotential height field at every time-step. These minima represent the detected centres of the systems.
\item  Vorticity Criterion: A vorticity threshold is imposed to retain physically relevant system centers. Specifically, we retained only those system centres where the mean relative vorticity at 600 hPa within a $4^\circ \times 4^\circ$ box around the detected centres exceeded $1 \times 10^{-5}$ s$^{-1}$ ($-1 \times 10^{-5}$ s$^{-1}$ in the Southern Hemisphere) \citep{kushwaha_2020}.
\end{itemize}
\item Tracking Algorithm:
\begin{itemize}
\item Nearest Neighbour Method: The tracks of the systems are generated using a standard nearest neighbour method. A system centre located at point P at time t$_{n+1}$ (P(t$_{n+1}$)) is assigned to the track of the centre Q(t$_n$), i.e., considered as the new position of the center previously at time t$_{n}$, if it is the nearest of all centres at t$_{n+1}$ subject to a maximum step distance of 500 km \citep{kushwaha_2020}.
\item Vorticity Difference Threshold: Additionally, a vorticity difference threshold is applied such that the vorticity difference between system centres at successive time steps does not exceed $5 \times 10^{-5}$ s$^{-1}$ \citep{kushwaha_2020}.
\end{itemize}
\end{enumerate}
Additionally, only tracks that persist for at least two days are retained. This criterion filters out short-lived disturbances and focuses the analysis on well-developed synoptic-scale systems, yielding a set of consistent and physically meaningful tracks. Genesis is defined as the first timestep at which a track satisfies all identification criteria, with the genesis location taken as the system centre at that time.

\noindent The analysis is restricted to the region bounded by 40$^\circ$E-130$^\circ$E and 24$^\circ$S-24$^\circ$N during October-January. Since the focus of this study is on synoptic systems of tropical origin, the poleward range excludes the influence of disturbances that are of extratropical origin, such as western disturbances \citep{dimri2015western}. We additionally discard systems poleward of 15$^\circ$S/N whose circulation is confined to pressures lower than 400 hPa, as these are primarily expected to be potential vorticity (PV) intrusions, cut-off lows, or tropical upper-tropospheric trough cells \citep{hoskins1985use, thorncroft1993two, sadler1974role, ramage1962subtropical}. 

\noindent Spatial distributions of genesis are studied using a kernel density estimate (KDE), a non-parametric estimate of the probability density 
\begin{equation}
f(x) = \frac{1}{nh}\sum_{i=1}^n K(\frac{x-x_i}{h}) 
\end{equation}
where $n$ is the number of observations, $h$ is the bandwidth parameter that controls the smoothness of the estimate, $x_i$ are the data points, and $K$ is the kernel function. In our case, $K$ is a Gaussian kernel of the form:  
\begin{equation}
    K(x) = \frac{1}{\sqrt{2\pi}}e^{-x^2/2}
\end{equation}

\noindent Anomalies for all variables are obtained after applying a Fourier-transform based band-pass filter that retains variability on timescales between 2–10 days. Column-integrated fields are computed as mass-weighted integrals:
\begin{equation}
    \langle \square \rangle = \frac{1}{g}\int_{P_t}^{P_o} \square dp
\end{equation} 
where $P_t$ is 100hPa and $P_0$ is 1000hPa.

\noindent We used a Large Language Model (GPT 5.6-6.2) as an aid in developing analysis strategies, improving presentation, discussing and connecting our results to the wider tropical dynamics literature. The model was not used to generate data, and the authors take full responsibility for all analyses, findings, and conclusions. 

\section{Genesis, Background Environment, and Classification}
\begin{figure}
\begin{center}
  \includegraphics[width=0.6\linewidth]{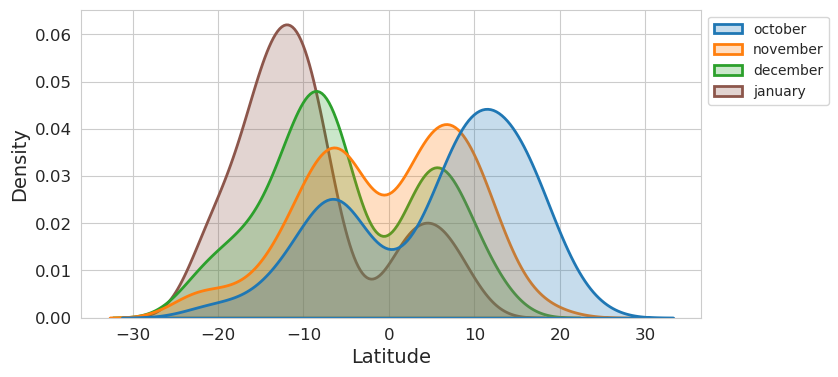}
  \caption{Distribution of the genesis location of systems as a function of latitude formed during October, November, December, and January. 
  }
  \label{fig2}
  \end{center}
\end{figure}
We begin by studying the genesis locations of synoptic systems during the NEM months. Figure~\ref{fig2} shows the monthwise kernel density estimates of genesis latitude during the NEM. Each month, the distribution exhibits a distinct bimodal structure, with peaks in both hemispheres, indicating two preferred latitude zones where genesis typically occurs. In October, the Northern Hemisphere (NH) distribution is broad, with its dominant peak centred near 12$^\circ$N. By November, the NH distribution begins to shift southward, while the Southern Hemisphere (SH) distribution broadens and its peak strengthens. In December, the SH peak becomes the dominant region, while the NH distribution continues its southward migration. In January, the NH peak reaches its southernmost position near 5$^\circ$N, and genesis is restricted to near the equator, whereas the SH distribution becomes dominant, with its peak centered near 12$^\circ$S. Thus, as the season progresses, the genesis region migrates southward and becomes increasingly meridionally confined in the NH, accompanied by a progressive strengthening of the SH genesis region. Consequently, there is a transition from predominantly NH-dominated genesis early in the season to SH-dominated genesis by the end of the NEM.

\begin{figure}
    \centering
    \begin{subfigure}{0.44\textwidth}
    \includegraphics[width=\linewidth]{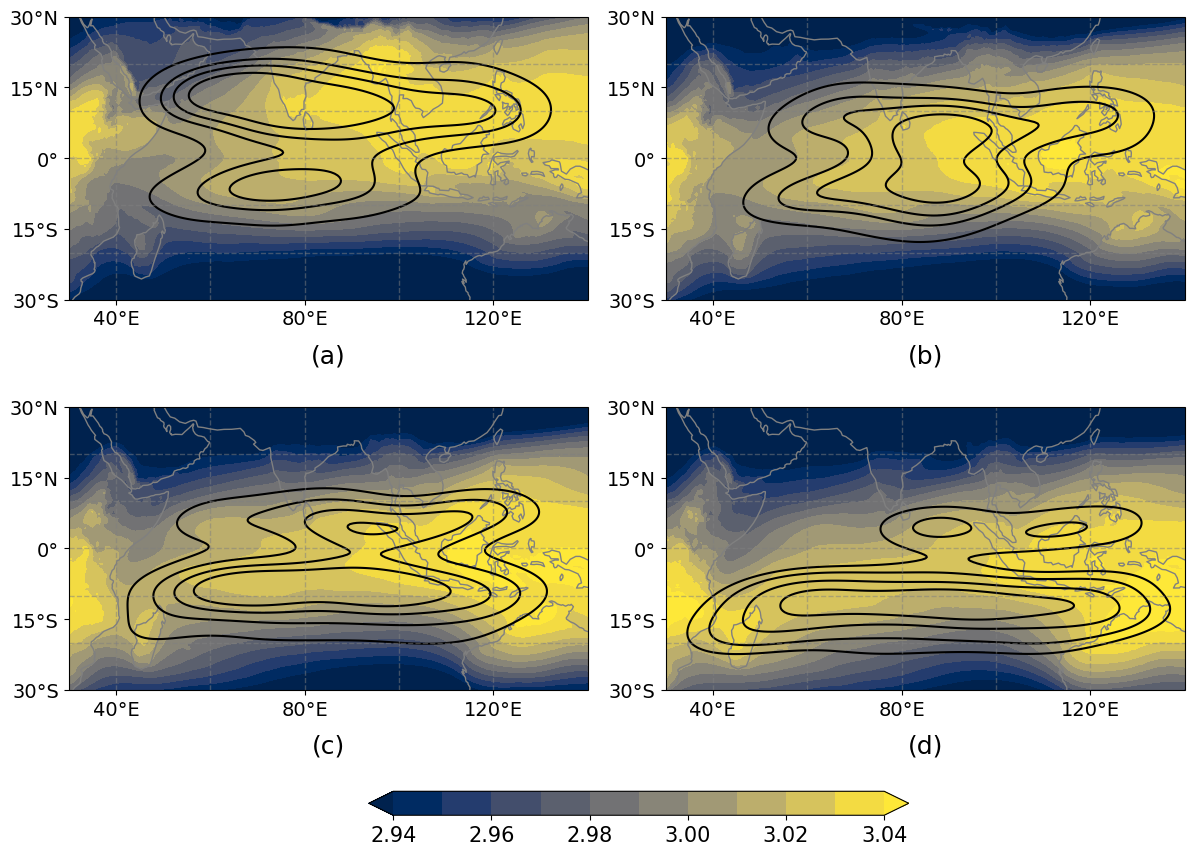}
    \caption*{(i)}
\end{subfigure}
\begin{subfigure}{0.44\textwidth}
    \includegraphics[width=\linewidth]{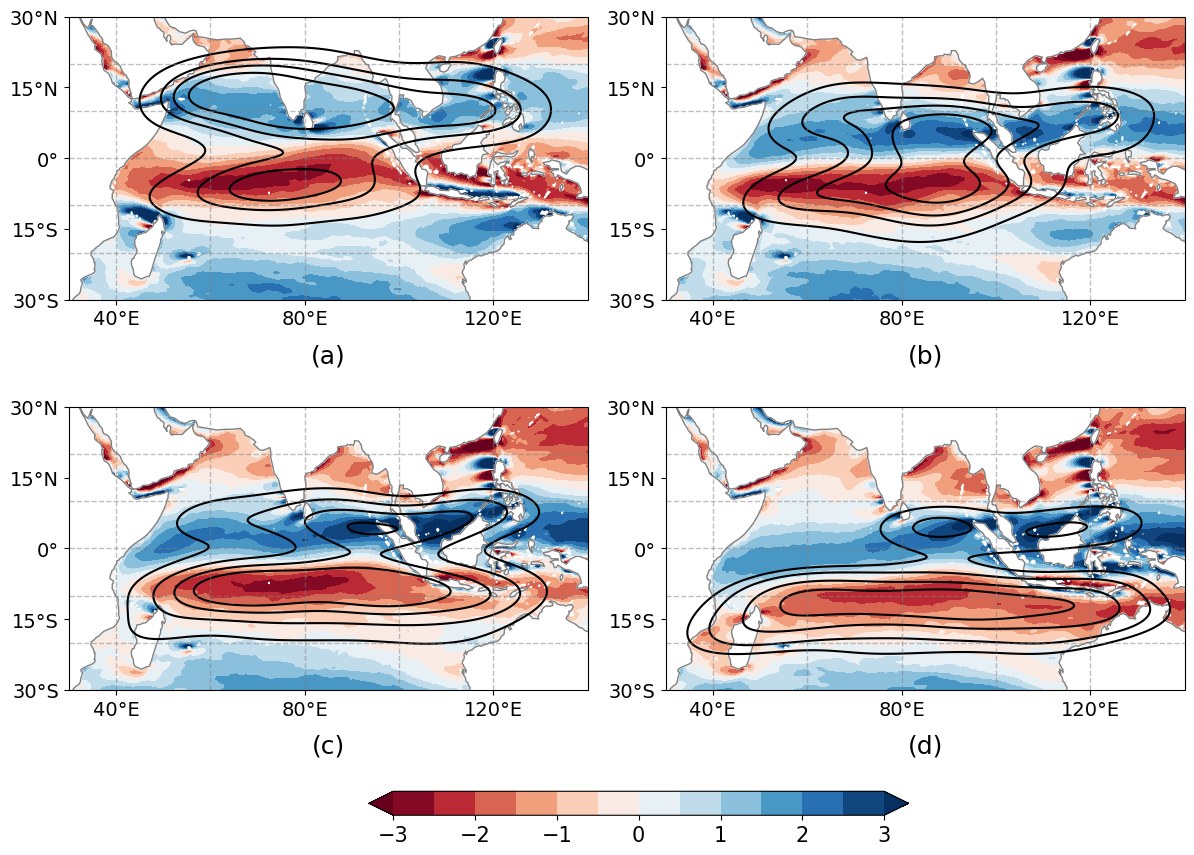}
    \caption*{(ii)}
\end{subfigure}
\caption{Monthly mean of (i) column-integrated moist static energy (MSE) (shading; $10^9$ J m$^{-2}$) and (ii) meridional gradient of zonal winds at 850 hPa $(-\frac{\partial u}{\partial y})$ (shading; $10^{-5}$ s$^{-1}$), each overlaid with the kernel density estimate of genesis location (contours) for (a) October, (b) November, (c) December, and (d) January.}
\label{fig3}
\end{figure}

\noindent To investigate this shift in the distribution of genesis latitudes by month and their relation with climatological background factors that can affect the formation of synoptic systems, we examine the kernel density estimate (KDE) of system genesis locations along with maps of column moist static energy (MSE) and relative vorticity (Figure \ref{fig3}). As the season progresses from October to January, the MSE distribution shifts southward and eastward, with the largest values concentrated over the Indo-Pacific  (Figure \ref{fig3}(i)). The KDE of genesis undergoes a similar southward and eastward migration, with the largest peak located along $10^\circ$S. While the genesis density and column MSE largely migrate together through the analysis period, the maxima in genesis density are not precisely collocated with the maxima in column MSE. One possible explanation is that MSE or moisture gradients, rather than MSE maxima alone, favour the development of tropical disturbances, as suggested by observational and idealised modeling studies \citep{sukhatme2014low, joy, adames2018interactions, feng_2020convectiveII, mayta2024stirring, mayta2025thermodynamic}.

\noindent Figure \ref{fig3}(ii) shows the monthly mean meridional gradient of the zonal wind ($-\partial u/\partial y$), which dominates the climatological relative vorticity, overlaid with the KDE of system genesis locations. The monthly evolution of relative vorticity is similar to the patterns observed for MSE and genesis density: as the season progresses from October to January, regions of high relative vorticity systematically shift southward and eastward, and become more meridionally confined. Moreover, throughout the season, i.e., across the four months, the maxima in genesis density consistently occur within regions of high relative vorticity.

\subsection{Joint Vorticity-Moisture Distribution}

\noindent Together, these results suggest a close relationship between regions of system genesis and the background environment: the latitudinal shift in the genesis distribution of synoptic systems coincides with the latitudinal shift in the background climatology of column MSE and the meridional gradient of zonal winds, especially the latter. This observation that genesis events occur more frequently in regions with higher values of relative vorticity and column MSE is consistent with prior studies showing that moist, high-vorticity environments favour the formation of monsoonal synoptic disturbances \citep{ditchek2016genesis, diaz2021evolution}.

\begin{figure}
    \centering
    \includegraphics[width=0.5\linewidth]{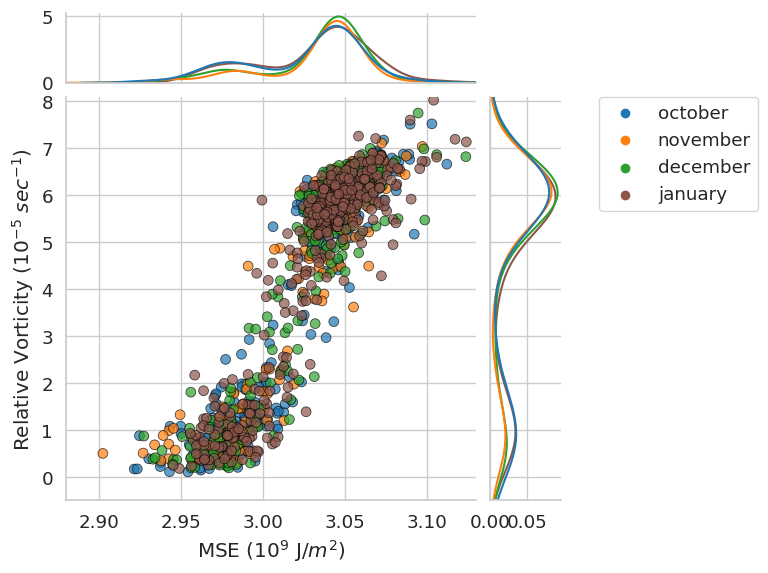}
    \caption{Joint distribution of column-integrated MSE and 600-hPa relative vorticity at genesis, with each point corresponding to one system. Systems cluster into two lobes, one with high MSE and strong cyclonic vorticity and the other with low MSE and cyclonic vorticity, which define the stronger and weaker populations. Marginal distributions are shown along each axis.}
    \label{fig4}
\end{figure}

\noindent Given the above coincidence of system genesis with regions of high MSE and vorticity throughout the season (Figure \ref{fig3}), we examine the joint distribution of relative vorticity and MSE of these synoptic systems at the time of genesis (Figure \ref{fig4}). The distribution is bimodal: most systems fall into one of two lobes, one with relatively high column MSE and strong cyclonic vorticity, and the other with lower values of both. Although a sparse band of intermediate states connects the lobes, the systems evidently favour two preferred regions of this phase space.

\noindent To assess whether the two-lobe structure is statistically significant, we projected the joint MSE–vorticity distribution onto its first principal component and applied Hartigan's dip test, a non-parametric test for departure from unimodality, to the resulting one-dimensional distribution \citep{hartigan1985dip}. Across all months, the projected distributions were found to depart significantly from unimodality ($p<0.001$). Combined with the presence of two well-defined maxima in the projected distributions, this provides strong evidence that the joint distribution of MSE–vorticity at genesis locations is bimodal. The monthly projected distributions and corresponding dip statistics are provided in the Supplementary Material (Table S1 and Figure S1). 

\noindent Previous classifications of monsoonal disturbances based solely on the pressure level where maximum vorticity is observed have identified distinct vertical structures, most notably mid-tropospheric and lower-tropospheric systems \citep{kushwaha_2020}. Such classifications provide important insights into the dynamical structure of these disturbances but do not account for their varying thermodynamic states. As a result, they might group together disturbances having very different thermodynamic structures, and separate disturbances whose mid- and lower-tropospheric vorticity maxima are merely different vertical manifestations of similar moisture–vortex coupling. Motivated by a growing body of literature emphasising the role of moisture and moisture–vortex coupling in monsoonal disturbances \citep{diaz2019monsoon, adames2018interactions}, we place moisture and vorticity on an equal footing, treating them as equally important dimensions in characterising these systems. The resulting framework distinguishes systems by their thermodynamic state as well as their circulation, which we interpret in terms of the coupling between circulation, moisture, and convection. This provides the basis for separating NEM synoptic disturbances into two distinct populations, which we examine separately in the following sections.

\subsection{Weak Temperature Gradient}

\noindent Tropical atmospheric motions have been interpreted within two broad dynamical frameworks \citep{yano2009scale}. One is based on balanced dynamics, in which gravity-wave adjustment rapidly removes horizontal temperature gradients and the leading-order thermodynamic balance is described by the weak-temperature-gradient (WTG) approximation \citep{sobel2000modeling, sobel2001weak, raymond2015balanced}. Under WTG balance, vertical motion is effectively slaved to diabatic heating. The other framework emphasizes wave dynamics, in which tropical disturbances are governed by rotational and stratification effects \citep{gill1980some, matsuno1966quasi, wheeler1999convectively}. Consistent with these two perspectives, observational studies have identified tropical disturbances spanning a spectrum from highly divergent, high-frequency modes to slower, more rotational modes \citep{roundy2012observed, yasunaga2012differencesI, yasunaga2012differencesII}. The moisture–gravity-wave framework provides a physical interpretation of this observed spectrum by interpreting tropical disturbances as a continuum of modes whose characteristics evolve with increasing moisture–convection coupling, ranging from fast gravity waves to slow moisture modes \citep{adames2019scale, respati2026moisture}. Within this framework, monsoon synoptic disturbances have been interpreted as moisture modes residing on the slow WTG manifold, with their evolution governed by the tight coupling between moisture, convection, and circulation \citep{adames2022basic}. However, a one-dimensional moisture–gravity-wave continuum does not fully capture the observed diversity of tropical motions, particularly the interplay with rotational constraints. The presence of two distinct lobes in our moisture–vorticity phase space, with one being moister and with higher vorticity, and the other being drier with lower vorticity, raises the question of whether both populations occupy the same dynamical regime within the tropical spectrum. To address this, we examine how closely each population satisfies WTG balance and compare their Rossby, Froude, and Burger numbers.

\begin{figure}
    \centering
        \begin{subfigure}{0.4\textwidth}
        \includegraphics[width=\linewidth]{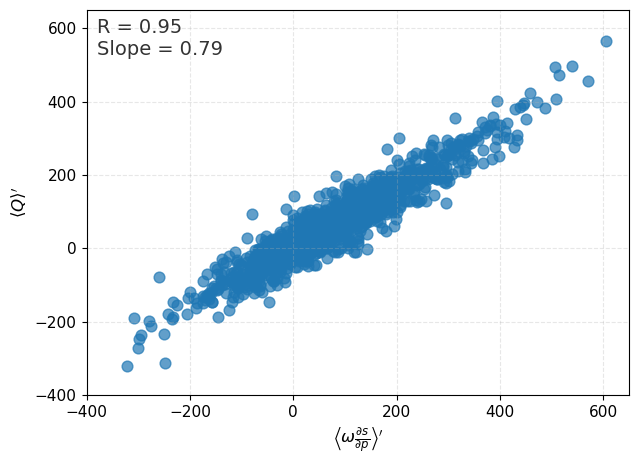}
        \caption{}
        \end{subfigure}
        \begin{subfigure}{0.4\textwidth}
        \includegraphics[width=\linewidth]{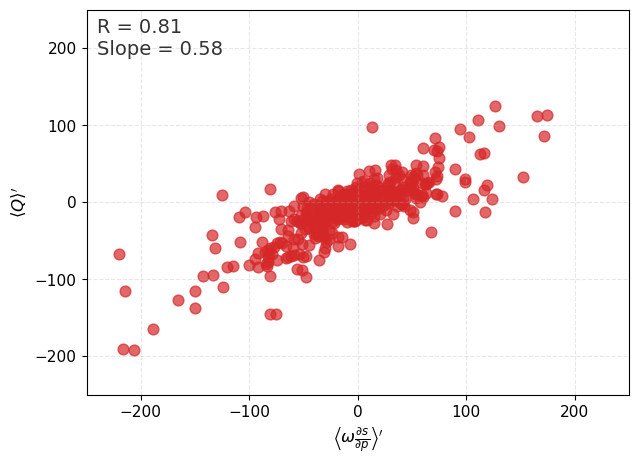}
      \caption{}
      \end{subfigure}
    \caption{Evaluation of Weak Temperature Gradient (WTG) balance for (a) stronger and (b) weaker systems, showing the column-integrated diabatic heating anomaly $\langle Q \rangle^\prime$ against adiabatic cooling by vertical motion $\langle \omega\,\partial s/\partial p \rangle^\prime$ (W\,m$^{-2}$). Each point represents one system at genesis, and tighter clustering along a line with a slope near unity indicates stronger adherence to the WTG balance.}
    \label{fig16}
\end{figure}

\noindent Under the WTG approximation, the thermodynamic equation reduces to a balance between diabatic heating and adiabatic cooling by vertical motion,
\begin{equation}
\langle \omega \frac{\partial s}{\partial p} \rangle ^\prime \simeq \langle Q \rangle  ^\prime
\label{eq:wtg}
\end{equation} 
where primes denote the 2--10-day band-pass anomalies, $\langle \cdot \rangle$ is the mass-weighted vertical integral in Eq.~(3), $Q$ is the diabatic heating rate, $s$ is the dry static energy, and $\omega $ is the vertical velocity. Each column-integrated term is then averaged horizontally within a $10^\circ \times 10^\circ$ box centered on the vortex at that time for each system. For each system, the values are averaged over three time steps ($-6$ hr, 0 hr, and $+6$ hr relative to genesis). Figure~\ref{fig16} shows the two terms plotted against each other, with each point corresponding to the mean centered on the genesis location identified for the individual system. For WTG balance to hold across a population, the two quantities in equation \ref{eq:wtg} should be highly correlated with a slope close to unity \citep{adames2021moisture}. The stronger systems exhibit substantially larger diabatic heating rates than the weaker systems, evident in the roughly threefold larger range in Fig. 5a, and approximately satisfy the WTG balance, with a correlation of 0.95 between the two terms and a slope of 0.79. The weaker systems also exhibit a positive relationship, but with greater scatter and a lower correlation of 0.81 and a slope of 0.58, indicating weaker adherence to WTG balance. This suggests that thermodynamic adjustment through vertical motion is the dominant balance for the stronger systems, whereas other dynamical processes, including rotational effects quantified below, play a more important role in the weaker systems. 

\subsection{Rossby, Froude and Burger Numbers}

\noindent Given the contrast in WTG balance between the two populations, we now examine why WTG balance holds for one population but not the other, using their Rossby and Froude numbers. Following \cite{adames2019scale,adames2022basic}, we estimate a propagation-based Froude number defined as $Fr = \frac{c_p}{c}$, where $c_p$ is the translation speed of the disturbance and $c$ is the gravity-wave speed. Unlike the conventional Froude number that is based on the characteristic flow velocity, this definition compares the gravity-wave adjustment timescale with the propagation timescale of the disturbance. The composite vertical divergence profile of the stronger systems is consistent with a first baroclinic mode, whereas that of the weaker systems suggests a second- or higher-order baroclinic structure having a much smaller amplitude. We therefore use gravity-wave speeds representative of the first and second baroclinic modes ($50\ ms^{-1}$ and $25 \ ms^{-1}$, respectively) when computing the Froude number (see Supplementary Figure S2 and Supplementary Table 2 for more details). The Rossby number is computed as $Ro =|\zeta|/|f|$, where $\zeta$ is the system's relative vorticity and $f$ is the Coriolis parameter evaluated at the latitude of the disturbance. 

\begin{figure}
    \centering
        \begin{subfigure}{0.4\textwidth}
        \includegraphics[width=\linewidth]{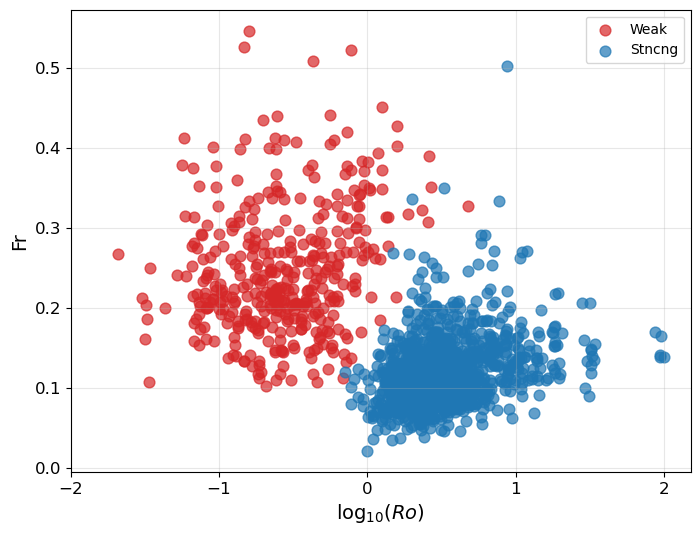}
        \caption{}
        \end{subfigure}
        \begin{subfigure}{0.4\textwidth}
        \includegraphics[width=\linewidth]{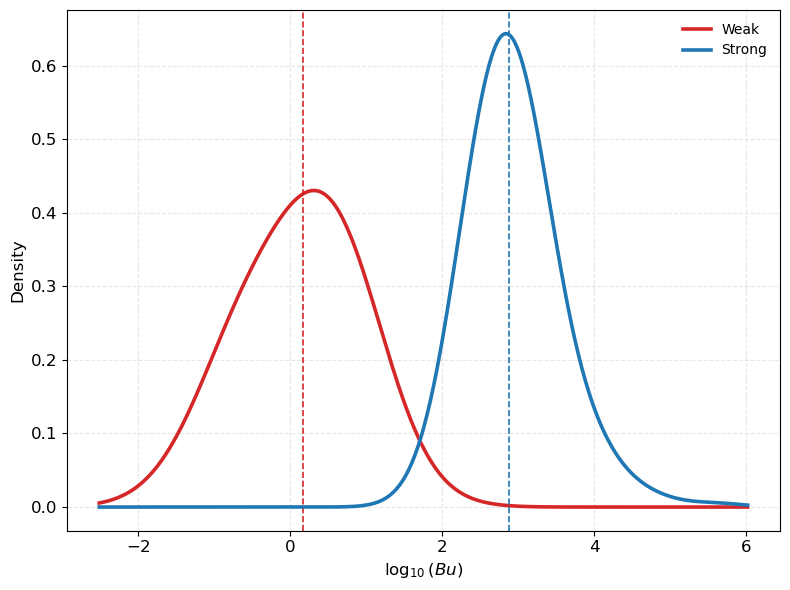}
      \caption{}
      \end{subfigure}
    \caption{(a) Nondimensional parameters for the stronger (blue) and weaker (red) systems: (a) Froude number $Fr = c_p/c$ versus $\log_{10} Ro$, where Rossby number $Ro = |\zeta|/|f|$, and (b) distribution of $\log_{10}Bu^*$, where $Bu^* = (Ro/Fr)^2$ is the modified Burger number. Gravity-wave speeds of 50 and 25~m\,s$^{-1}$ are used for the stronger and weaker systems, respectively. The stronger systems cluster at $Ro > 1$ with larger $Bu^*$, whereas the weaker systems typically have $Ro \sim \mathcal{O}(0.1)$ and $Bu^* \sim \mathcal{O}(1)$. The dashed lines in (b) mark the medians.}
    \label{fig17}
\end{figure}

\noindent As seen in Figure \ref{fig17}a, both populations have Froude numbers smaller than unity, although the weaker systems span a broader range of Froude numbers ($0.1 < Fr < 0.6$) than the stronger systems ($Fr < 0.3$). Thus, gravity-wave communication across the disturbances is rapid relative to their propagation in both populations. A more pronounced distinction emerges in the Rossby numbers. The weaker systems predominantly exhibit \(Ro<1\), indicating that planetary rotation exerts a stronger constraint that allows horizontal pressure and temperature gradients to be sustained following gravity-wave adjustment. In contrast, the stronger systems predominantly exhibit \(Ro>1\), placing them outside the small Rossby-number regime while retaining rapid gravity-wave communication. These contrasting dynamical characteristics are consistent with the tighter WTG balance observed in the stronger systems and the departures from this balance in the weaker systems.

\noindent To combine the rotational and propagation characteristics of the disturbances, we define a modified Burger number, \(Bu^*=(Ro/Fr)^2\), where \(Ro=|\zeta|/|f|\) and \(Fr=c_p/c\). Unlike the conventional Burger number that compares rotation and stratification strengths \citep[see, for example,][]{roulstone,SS}, this measure incorporates both the intensity and translation speed of the disturbance. As seen in Figure \ref{fig17}b, the two populations separate clearly in \(Bu^*\). Larger values ($\log_{10}Bu^*$ predominantly greater than $1$), characteristic of the stronger systems, reflect the combination of weak planetary rotational constraints and rapid gravity-wave communication relative to system propagation. Smaller values ($\log_{10}Bu^*$ lies predominantly between $-1$ and $1$), characteristic of the weaker systems, indicate a greater role for planetary rotation, despite relatively rapid gravity-wave communication. Since $Fr$ differs much less between the populations than $Ro$, the separation in $Bu^*$ is driven primarily by differences in $Ro$. 
Although \(Bu^*\) is not a formal asymptotic criterion for WTG balance, the separation is consistent with the independently diagnosed WTG characteristics of the two populations.

\noindent Taken together, these results indicate that the two populations occupy different dynamical regimes. The stronger population is characterised by rapid gravity-wave adjustment and weak planetary rotation constraints along with evolution on a WTG slow manifold. In contrast, the weaker systems exhibit larger departures from WTG balance and a stronger planetary rotation constraint on gravity-wave adjustment, indicating a regime more aligned with quasi-geostrophic (QG) scaling. Therefore, while the stronger systems can be accommodated within the moisture–gravity-wave continuum, the weaker systems cannot. Their stronger rotational constraints and the persistence of horizontal temperature gradients suggest that they occupy a regime more consistent with Rossby or mixed moisture–Rossby modes located toward the rotationally constrained end of the tropical wave spectrum \citep{sobel_2000, adames2021moisture}.

\section{Structure of the synoptic systems}

The separation of the systems into two distinct populations in MSE–relative vorticity space and their differing dynamical regimes raises the question of whether, and precisely how, the two types of systems vary in their structure. We first tabulate the number of systems identified in both hemispheres in each population.

\noindent Specifically, Table \ref{table1} summarises the mean number of synoptic systems per NEM season averaged over 22 seasons (1998-2020) and their standard deviations for the Northern Hemisphere (NH) and Southern Hemisphere (SH). Overall, more systems are observed in the SH than in the NH, because weaker systems occur more frequently in the SH, while the frequency of stronger systems is comparable between the two hemispheres. Stronger systems are more frequent than weaker systems in both hemispheres, although this contrast is considerably more pronounced in the NH.

\begin{table}[ht]
\captionof{table}{Mean and standard deviation of the number of synoptic systems per Northeast Monsoon season (October--January, [1998-2020]), for the Northern (left) and Southern (right) Hemispheres, separated into weaker and stronger populations.}
\begin{minipage}{0.48\textwidth}
\centering

\begin{tabular}{lcc}
\hline
NH & Mean & Std. Dev. \\
\hline
Weaker systems & 5 & 2 \\
Stronger systems  & 24 & 4 \\
Total    & 29 & 6 \\
\hline
\end{tabular}
\end{minipage}
\hfill
\begin{minipage}{0.48\textwidth}
\centering
\begin{tabular}{lcc}
\hline
SH & Mean & Std. Dev. \\
\hline
Weaker systems & 12 & 6 \\
Stronger systems  & 25 & 6 \\
Total    & 37 & 9 \\
\hline
\end{tabular}
\end{minipage}
\label{table1}
\end{table}

\subsection{Vertical Structure}
 
\begin{figure}
    \centering
    \begin{subfigure}{0.4\textwidth}
        \includegraphics[width=\linewidth]{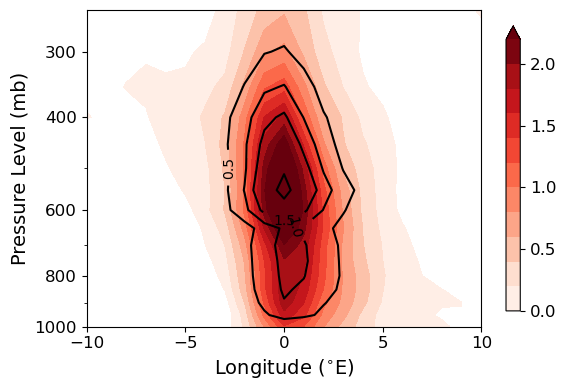}
        \caption{}
    \end{subfigure}    
    \begin{subfigure}{0.4\textwidth}
        \includegraphics[width=\linewidth]{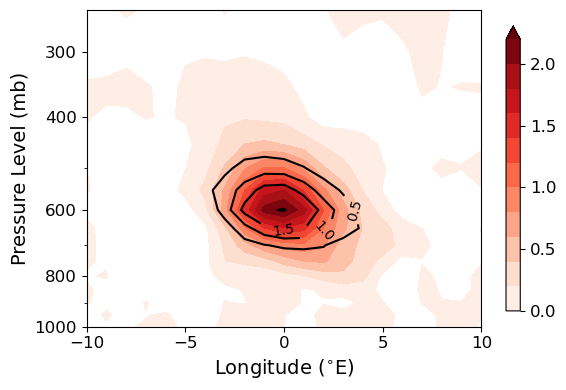}
        \caption{}
    \end{subfigure}
    \caption{Vertical structure of relative vorticity (shading, 10$^{-5}$ s$^{-1}$) and PV anomaly (contours, 10$^{-1}$ PVU) at genesis, composited relative to the vortex centre (0 $^{\circ}$  = vortex-centre longitude), for (a)  stronger and (b) weaker systems in the NH.}
    \label{fig5}
    
\end{figure}

\noindent  We first examine the composite vertical structure of the two populations in the NH. Figure \ref{fig5} presents composites of potential vorticity (PV; contours) and relative vorticity (shaded) anomalies. In both populations, the PV structure closely mirrors that of the relative vorticity. The stronger systems (Figure \ref{fig5}a) exhibit a deep, vertically coherent, and upright structure, with maximum relative vorticity in the middle troposphere (above the 600 hPa level) and extending from approximately 1000 to 300 hPa. In contrast, the weaker systems (Figure \ref{fig5}b) have vorticity largely confined to the middle troposphere, between 300 and 800 hPa, and slightly tilt westward with height. A two-sided Student's $t$-test at the 95\% confidence level indicates that the composite anomalies are statistically significant, confirming the distinct vertical structures of the two populations: a deep, vertically coherent vortex in the stronger systems and a more confined middle-tropospheric structure in the weaker systems (Supplementary Figures S3).
The two populations differ not only in their vortex strengths but also in the vertical structure of the vortex itself. Although relative vorticity is substantially larger for the stronger systems, the PV anomalies are comparable between the two populations, implying that there are compensating differences in static stability, which is indeed higher near 600 hPa in the weaker systems (Supplementary Figure S4). Composites of both populations also differ from canonical LPSs, which exhibit two distinct PV maxima and a single relative-vorticity maximum in the lower troposphere \citep{boos2015adiabatic, hunt2016structure}. We return to the reason for this difference in the Discussion. The corresponding composites for the SH are shown in Supplementary Figure S5. The systems appearing in the SH exhibit qualitatively the same vertical structures as their NH counterparts, although the corresponding anomalies appear stronger than in the NH.

\begin{figure}
    \centering
    \begin{subfigure}{0.4\textwidth}
        \includegraphics[width=\linewidth]{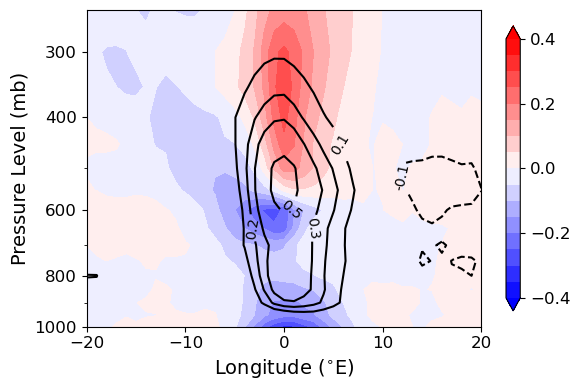}
        \caption{}
    \end{subfigure}
    \begin{subfigure}{0.4\textwidth}
    \includegraphics[width=\linewidth]{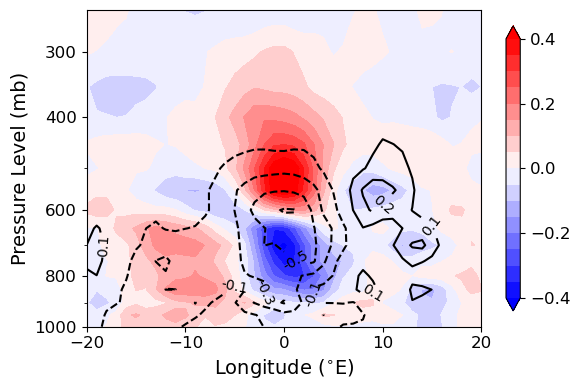}
        \caption{}
    \end{subfigure}
    \caption{Vertical structure of temperature anomaly (shading, K) and specific humidity anomaly (contours, g/kg) at genesis (0 $^{\circ}$  = vortex-centre longitude) for (a) stronger and (b) weaker systems in the NH.}
    \label{fig6}
\end{figure}
\noindent As for their thermodynamic fields, Figure \ref{fig6} shows composites of temperature (shading) and moisture anomalies (contours). Clearly, both categories have warm anomalies above cold anomalies, with the transition appearing close to the level of maximum vorticity. However, the stronger systems (Figure \ref{fig6}a) have anomalies extending across the depth of the troposphere from near-surface to above 200 hPa, whereas in the weaker systems they are confined to the middle troposphere (300–900 hPa). In the weaker systems, these horizontal temperature gradients are consistent with their departure from WTG balance, which, since both populations have $Fr<1$, reflects the stronger rotational constraint on these systems rather than slow gravity-wave adjustment.

\noindent The structure of moisture anomalies is also starkly different between the two populations. In stronger systems, positive moisture anomalies are co-located with the circulation centre and extend through the vertical column, consistent with deep convection. In contrast, weaker systems display out-of-phase moisture anomalies, with drying near the system centre and moistening displaced to the east. The temperature and moisture anomalies in both populations are statistically significant at the 95\% confidence level based on a two-sided Student's $t$-test (Supplementary Figures S6 and S7). Thus, the two populations exhibit distinct patterns in the relation between circulation and moisture. Similar structures are observed for systems in the SH (Supplementary Figure S8), with anomalies of comparable magnitude to those found in the NH.

\begin{figure}
    \centering
    \begin{subfigure}{0.4\textwidth}
        \includegraphics[width=\linewidth]{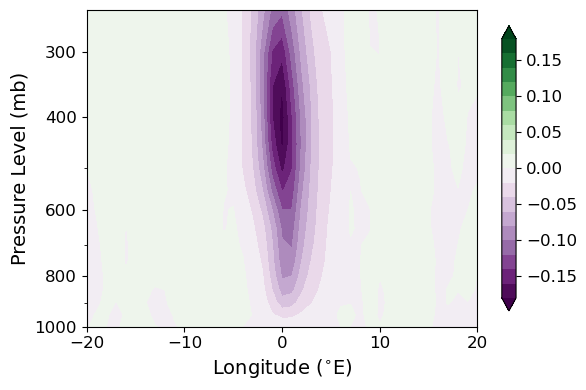}
        \caption{}
    \end{subfigure}
    \begin{subfigure}{0.4\textwidth}
        \includegraphics[width=\linewidth]{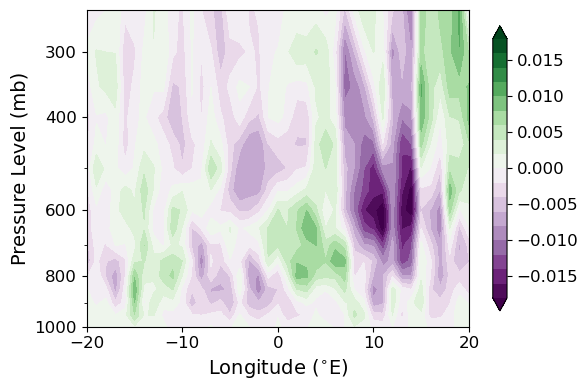}
        \caption{}
    \end{subfigure}
    \caption{Vertical structure of vertical velocity anomaly (Pa s$^{-1}$; negative values denote ascent) at genesis (0 $^{\circ}$  = vortex-centre longitude) for (a)  stronger and (b) weaker systems in the NH.}
    \label{fig7}
\end{figure}

\noindent We also consider the composite vertical velocity fields (Figure \ref{fig7}), which are expected to be closely related to the latent heating profile \citep{schumacher_2004}. Strong systems exhibit a well-defined, upright structure of vertical velocity, with maximum ascent occurring above the vortex centre, around 400 hPa. Together with the corresponding divergence profile (Supplementary Figure S2a), this vertical structure is consistent with the vertical velocity profile expected of a first-baroclinic mode. Such a vertically upright and top-heavy ascent profile has been shown to be favourable for growth in the presence of cloud radiative feedbacks \citep{raymond_2007, inoue_2020}. The weaker systems, on the other hand, display a less coherent pattern of ascent, with regions of descent interspersed with weaker ascent. The strongest ascent for the weaker population occurs on average approximately 10$^\circ$–15$^\circ$ east of the centre of the system and is aligned with the region of maximum moistening, while the corresponding divergence profile (Supplementary Figure S2b) displays a more complex vertical structure in contrast to the stronger systems. Unlike the stronger systems, the vertical velocity anomalies in the weaker population do not form a statistically significant coherent structure at the 95\% confidence level, with significance occurring only in scattered regions (Supplementary Figure S9). Similar patterns are observed for both populations in the SH, although the weaker systems exhibit smaller ascent magnitudes there (Supplementary Figure S10).

\noindent In summary, the stronger systems maintain a deep, vertically coherent vortex with collocated moisture and top-heavy ascent. By contrast, the weaker systems are mid-tropospheric vortices, with weak moistening and ascent displaced eastward of the circulation centre, indicating a weaker and less coherent coupling between the circulation and convection.

\subsection{Pre-genesis evolution}

\begin{figure}
    \centering
        \begin{subfigure}{0.4\textwidth}
        \includegraphics[width=\linewidth]{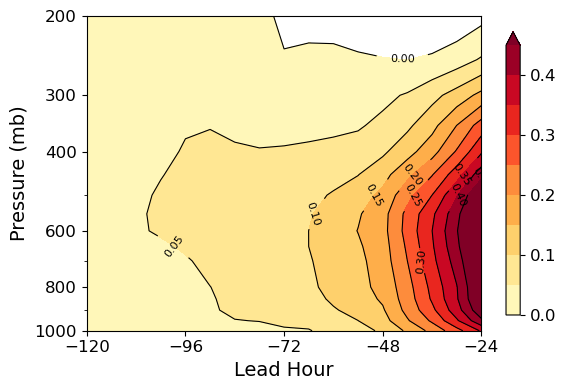}
        \caption{}
        \end{subfigure}
        \begin{subfigure}{0.4\textwidth}
        \includegraphics[width=\linewidth]{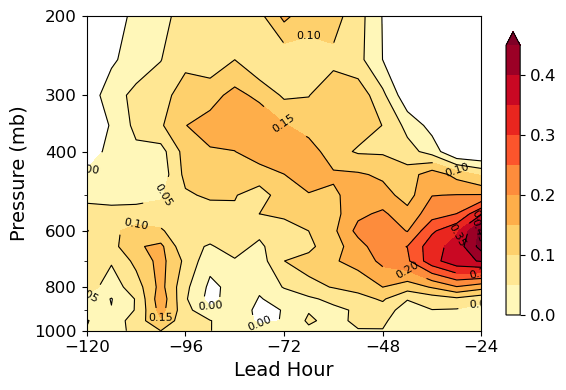}
      \caption{}
      \end{subfigure}
    \caption{Pressure–lag composites of relative vorticity anomalies ($\times 10^{-5} s^{-1}$)for 120 to 24 h before the first identification, obtained by following synoptic system's 600-hPa geopotential minimum backward in time, for (a) stronger and (b) weaker systems.}
    \label{figa}
\end{figure}

\noindent While describing the relative vorticity field, we noted that the strong population has deep and coherent anomalies, whereas the weak systems are largely confined to the middle troposphere. Here, we examine where the first signs of these systems emerge, i.e., we look at the precursors before the systems are identified at Day 0. Specifically, in Figure \ref{figa}, we consider the evolution of their relative vorticity anomaly over a 5-day period preceding their first identification, by backtracking synoptic systems using the minima of their geopotential field. For the stronger systems (Figure \ref{figa}a), the first coherent anomaly appears in the middle troposphere near 500-600 hPa, and develops over time into a deep synoptic low. This suggests that the middle troposphere plays an important role in the development of these stronger synoptic systems. A similar observation was made by \cite{mishra2021development} for the SWM, and is consistent with prior studies that identify mid-tropospheric vorticity anomalies as being important precursors for tropical disturbances, operating either through the process of top-to-down descent of the vortex or a bottom-up thermodynamic preconditioning pathway \citep{bister1997genesis, harr1996transformation, ritchie1997scale, raymond2007evolution, raymond2011thermodynamics, nolan2007trigger}. For the weaker systems, in contrast, the first coherent anomaly is observed in the middle to upper troposphere near 300-400 hPa (Figure~\ref{figa}b). This anomaly subsequently descends into the middle troposphere but does not develop into a deep synoptic low. Thus, while both populations emerge in the middle to upper-middle troposphere, the stronger population couples with moisture to develop into deep synoptic lows, whereas the weaker systems largely remain as dry mid-tropospheric vortices.

\subsection{Horizontal Structure}

The relative phasing between vorticity, vertical velocity, and precipitation provides indications of the dynamics of a disturbance, in particular whether ascent is set by the balanced circulation acting on the background thermal gradient or by moist processes tied to the convection itself. During the SWM, precipitation is typically displaced to the southwest of the vortex center. This asymmetry has often been interpreted within a QG framework, in which the location of ascent is set by the interaction of the synoptic-scale circulation with the background thermal gradient \citep{rao1970diagnostic, boos2015adiabatic, murthy2020quasigeostrophic}. Other studies instead attribute the ascent to moist processes, with QG ascent leading the rainfall to the west and radiatively driven vertical motion sustaining the convection \citep{adames2018moisture}. Since the QG mechanism ties the position of ascent to the background thermal gradient, and that gradient reverses during the NEM, it predicts a correspondingly reorganised phase relationship between the vortex, ascent, and precipitation. The NEM thus provides a natural test of whether the vortex-ascent-precipitation relationships that occur in the SWM, and the mechanisms behind them, carry over to a season with a reversed background gradient.

\begin{figure}
    \centering
        \begin{subfigure}{0.4\textwidth}
        \includegraphics[width=\linewidth]{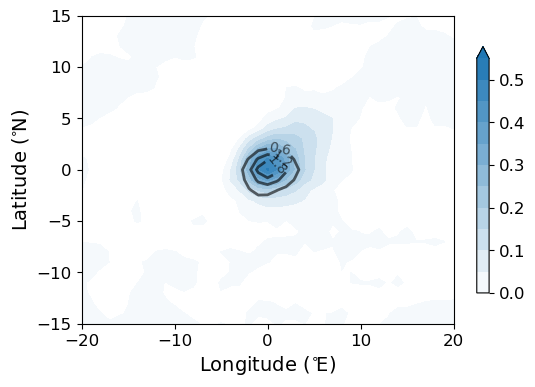}
        \caption{}
        \end{subfigure}
        \begin{subfigure}{0.4\textwidth}
        \includegraphics[width=\linewidth]{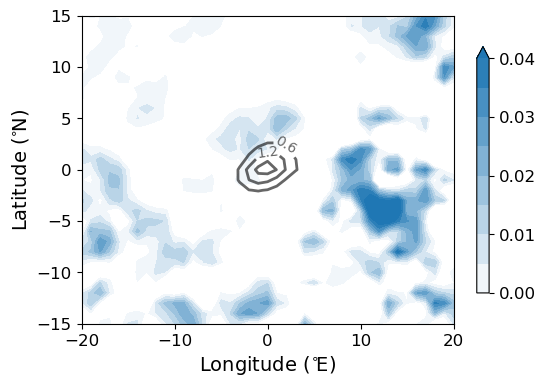}
      \caption{}
      \end{subfigure}
    \caption{Composite anomalies of relative vorticity (contours; $\times10^{-5}$\,s$^{-1}$) and precipitation (shading; mm) at genesis, composited relative to the vortex centre, for (a) stronger and (b) weaker systems. Note the different shading scales in (a) and (b): the weaker systems precipitate far less.}
    \label{fig8}
\end{figure}

\begin{figure}
    \centering
        \begin{subfigure}{0.4\textwidth}
        \includegraphics[width=\linewidth]{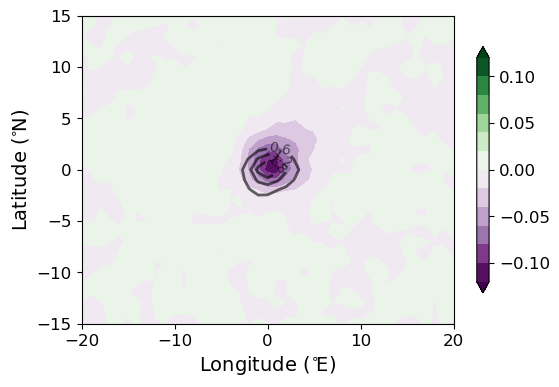}
        \caption{}
        \end{subfigure}
        \begin{subfigure}{0.4\textwidth}
        \includegraphics[width=\linewidth]{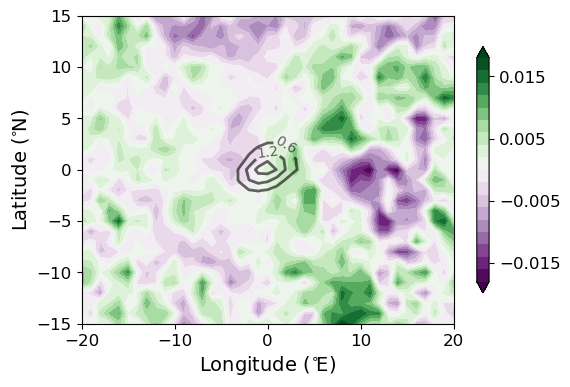}
      \caption{}
      \end{subfigure}
    \caption{As in Figure \ref{fig8}, but for relative vorticity (contours; $\times10^{-5}$\,s$^{-1}$) and vertical velocity (shading; Pa\,s$^{-1}$; negative denotes ascent) at genesis, for (a) stronger and (b) weaker systems. Note the different shading scales in (a) and (b): ascent in the weaker systems is roughly an order of magnitude weaker.}
    \label{fig9}
\end{figure}

\noindent Figure \ref{fig8} shows composites of relative vorticity at 600 hPa and precipitation at the time of genesis, for systems in the NH. In the stronger population, precipitation is organised and largely contained within 5$^\circ$ of the centre, with a northeastward extension. Weaker systems, by contrast, show more scattered precipitation that is sparse near the vortex with its largest values occurring around 10$^\circ$-15$^\circ$ east of the vortex center. Overall, the weaker systems exhibit much smaller precipitation rates. Composites of relative vorticity and vertical velocity (Figure \ref{fig9}) reinforce this distinction between the two populations. In the stronger systems, the ascent is compact and collocated with the vortex, coinciding with the precipitation, so that circulation, ascent, and rainfall form a single tightly organised system. Both precipitation and ascent anomalies form statistically significant and spatially coherent structures at the 95\% confidence level based on a two-sided Student's $t$-test (Supplementary Figures S11a and S12a). In the weaker systems, in contrast, both the ascent and the precipitation are diffuse and displaced eastward of the vortex. Although some statistically significant anomalies occur in both fields, they are weak and spatially scattered (Supplementary Figures S11b and S12b). The vertical-velocity anomalies are also an order of magnitude weaker than in the stronger systems and spatially patchy (note the different scales in Figure \ref{fig9}). Neither ascent nor precipitation exhibits a coherent spatial structure or a well-defined phase relationship. A significant contrast between the populations is therefore in how tightly convection is organised about the circulation: in the stronger systems the vortex, ascent, and precipitation are collocated and coherent, whereas in the weaker systems convection is disorganised and displaced from the vortex, indicating a much looser coupling between the circulation and its convection.

\noindent The phase relationship observed during the NEM thus differs markedly from the canonical SWM structure, in which precipitation occurs to the southwest of the vortex center: the stronger systems have the precipitation maximum collocated with the vortex, with a northeastward bias, while the weaker systems have weak, incoherent precipitation displaced to the east of the vortex center. Such eastward displacement of precipitation were also noted by \citet{suhas2023monsoon} in their idealised shallow-water simulations without a meridional moisture gradient.

\section{Precipitation}

\noindent As synoptic-scale weather systems can contribute significantly to seasonal and extreme rainfall \citep{chakraborty2016synoptic, houze2017multiscale, ajayamohan2010increasing, nikumbh2020large}, we now quantify the rainfall contrast between the two populations. Figure \ref{fig8} showed that the horizontal distribution of precipitation differs substantially between the two populations. For stronger systems, the precipitation is compact and concentrated near the vortex centre with a northeast extension, whereas for weaker systems it is weaker and more dispersed, with its largest values 10-15$^\circ$ east of the vorticity maximum. To compare the rainfall associated with each population, we define analysis boxes that reflect these contrasting structures: a 16$^\circ\times16^\circ$ box centred on the vortex for the stronger systems, comparable to the 8$^\circ$ radius domain used by \cite{hunt2019relationship}, and a larger zonally elongated 16$^\circ\times20^\circ$ box, extending from 5$^\circ$ west to 15$^\circ$ east of the vortex centre for the weaker systems, chosen to capture their displaced rainfall (a representative example of the boxes used is shown in Supplementary Figure S13).

\begin{table}[ht]
\captionof{table}{Mean and standard deviation of lifetime-accumulated, box-mean precipitation (mm) per system during October--January (1998--2020), for the Northern (left) and Southern (right) Hemispheres, for each of the two populations.}
\begin{minipage}{0.48\textwidth}
\centering

\begin{tabular}{lcc}
\hline
NH & Mean & Std. Dev. \\
\hline
Weaker systems & 7.55 & 7.04 \\
Stronger systems  & 42.35 & 29.46 \\
Total    & 36.04 & 29.99 \\
\hline
\end{tabular}
\end{minipage}
\hfill
\begin{minipage}{0.48\textwidth}
\centering
\begin{tabular}{lcc}
\hline
SH & Mean & Std. Dev. \\
\hline
Weaker systems & 10.44 & 8.68 \\
Stronger systems  & 48.33 & 37.58 \\
Total    &  35.86 & 35.91\\
\hline
\end{tabular}
\end{minipage}
\label{table2}
\end{table}

\noindent Table~\ref{table2} reports the mean and standard deviation of the lifetime-accumulated, box-mean precipitation per system for the two populations in each hemisphere ("Total" denotes pooled statistics for all tracked systems, regardless of weaker or stronger). On average, weaker systems produce much less rainfall than stronger systems, by a factor of about five to six in each hemisphere. This contrast reflects partly the stronger positive moisture anomalies of the stronger systems, which are collocated with the vortex, whereas in the weaker systems the moisture anomaly is displaced to the east (Figure~\ref{fig6}). Each population produces more rainfall per system in the SH than in the NH. However, weaker systems make up a larger fraction of all systems in the SH (Table~\ref{table1}), which offsets this difference, and thus the mean rainfall across all systems is comparable between the two hemispheres.

\begin{figure}
    \centering
    \begin{subfigure}{0.4\textwidth}
        \includegraphics[width=\linewidth]{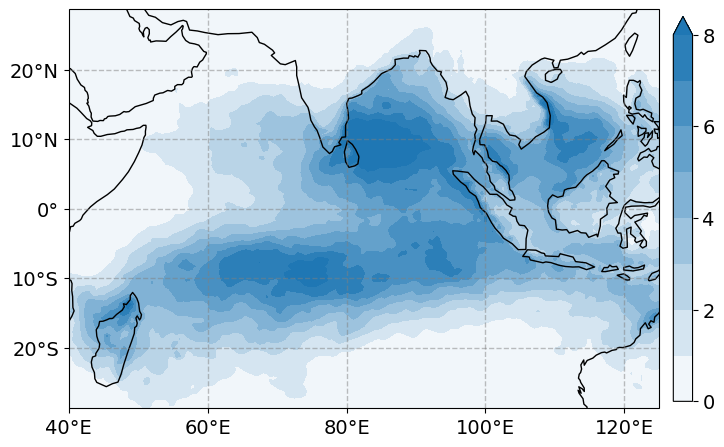}
        \caption{}
    \end{subfigure}
    \begin{subfigure}{0.4\textwidth}
        \includegraphics[width=\linewidth]{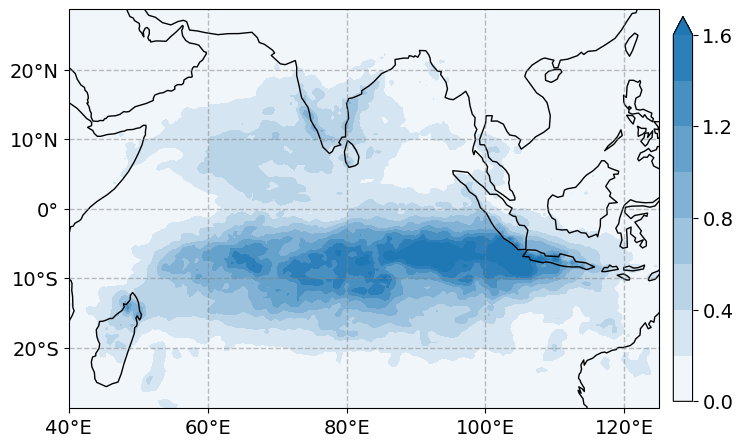}
        \caption{}
    \end{subfigure}
    \caption{Spatial distribution of rainfall per system (mm\,system$^{-1}$), i.e., total rainfall in each population divided by the number of systems, for (a) stronger and (b) weaker systems during October--January. Note the different shading scales in (a) and (b): the weaker systems produce far less rainfall per system.}

    \label{fig11}
\end{figure}

\noindent The spatial distribution of rainfall largely inherits the genesis climatology described above (Figure~\ref{fig3}). Both populations show two broad precipitation maxima (Figure \ref{fig11}), one in each hemisphere, together with a longitudinal preference that follows from the genesis locations of the two populations  (Supplementary Figure S14). In the NH, weaker systems produce most of their rainfall over the southern Arabian Sea, whereas stronger systems generate more intense and widespread rainfall, greatest over the southern Bay of Bengal, followed by the South China Sea, and least over the Arabian Sea. Over India, stronger systems contribute most to rainfall, concentrated along the east coast and not penetrating far north, while the rainfall of the weaker systems lies predominantly along the west coast (Supplementary Figure S15). This rainfall pattern during the NEM contrasts with that of the SWM, during which rainfall associated with LPSs is concentrated over the northern Bay of Bengal and central India \citep{hurley2015global, hunt2019relationship}.  This contrast is consistent with the reversal of the large-scale environment between the two seasons, as during the NEM the low-level flow is easterly and the maxima of column MSE and background cyclonic vorticity are located much farther south (Figure~\ref{fig3}). In the SH, rainfall from both populations is concentrated near $10^\circ$ S, but again shows contrasting longitudinal preferences: weaker systems rain more over the eastern southern Indian Ocean and stronger systems over the western southern Indian Ocean.

\begin{figure}
    \centering
    \begin{subfigure}{0.4\textwidth}
        \includegraphics[width=\linewidth]{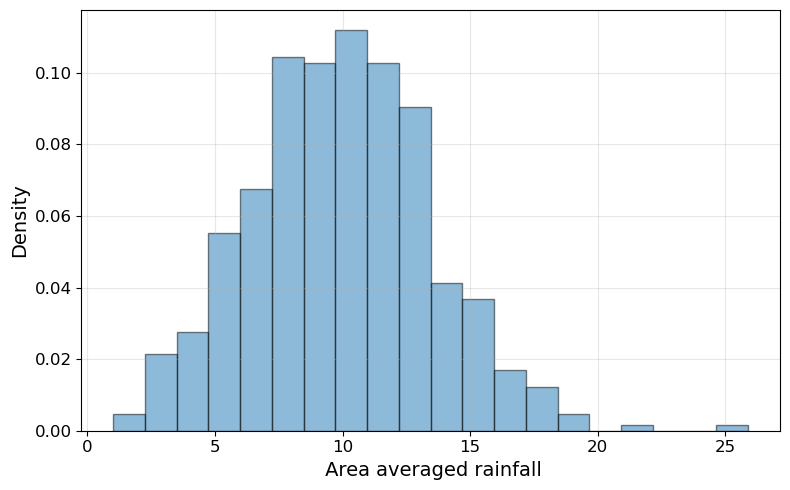}
        \caption{}
    \end{subfigure}
    \begin{subfigure}{0.4\textwidth}
        \includegraphics[width=\linewidth]{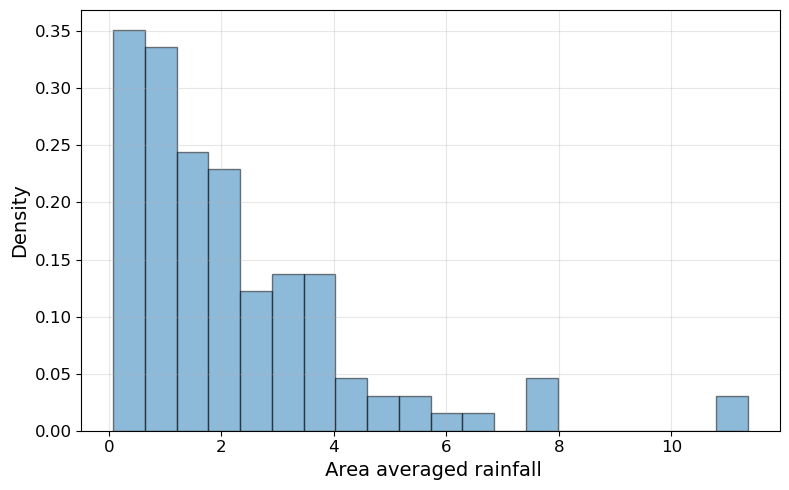}
        \caption{}
    \end{subfigure}

    \caption{Distribution of system mean, area-averaged precipitation rate (mm\,day$^{-1}$)for (a) stronger and (b) weaker systems in the NH. Note the different horizontal axis ranges: the stronger systems follow a broad, approximately unimodal distribution, whereas the weaker systems are strongly positively skewed toward low rates with an approximately exponential distribution.}
    \label{fig12}
\end{figure}

\noindent Figure \ref{fig12} shows the distribution of systems appearing in the NH by their system-mean, area-averaged precipitation rate. Weaker systems exhibit a strongly positively skewed distribution, with a mode at the lowest rainfall values, indicating that most systems produce little rainfall while progressively wetter systems become increasingly rare. The distribution appears exponential, as supported by its approximately linear complementary cumulative distribution on semi-logarithmic axes (not shown) and by its skewness (2.00) and excess kurtosis (5.17), which are close to the values expected for an exponential distribution (2 and 6, respectively), and by the ratio of the standard deviation to the mean of the lifetime-accumulated rainfall, which is close to unity as expected for an exponential distribution. Stronger systems, in contrast, exhibit a much broader, approximately unimodal distribution that peaks at a moderate, non-zero rainfall intensity and extends toward higher rainfall values, similar to the distribution reported for monsoon depressions during SWM \citep{vishnu2023observed}. The distribution is only weakly positively skewed and exhibits a slightly heavier tail than a Gaussian distribution (skewness = 0.29; excess kurtosis = 0.50). Consequently, the upper end of the rainfall distribution is dominated almost entirely by stronger systems, which not only produce greater mean rainfall but also contain a much larger proportion of intensely precipitating disturbances.

\subsection{Sensitivity to column moisture}

\noindent The two populations exhibit moisture anomalies of comparable amplitude, with peak values of column moisture in the region of maximum precipitation being approximately 55 $kg\,m^{-2}$ for the stronger and 45 $kg\,m^{-2}$ for the weaker systems (Supplementary Figure S16). However, the weaker systems are considerably drier, and their precipitation responses differ substantially. This raises the question of what controls the differences in precipitation sensitivity to column moisture between the two populations. Tropical precipitation is strongly regulated by column relative humidity (RH), with precipitation generally increasing nonlinearly with column moisture, particularly through its sensitivity to free-tropospheric humidity \citep{raymond_2000,bretherton_2004, rushley_2018, holloway_2009}. To investigate why precipitation differs markedly between the two populations, we first examine the relationship between precipitation and column relative humidity.

\begin{figure}
    \centering
        \begin{subfigure}{0.4\textwidth}
        \includegraphics[width=\linewidth]{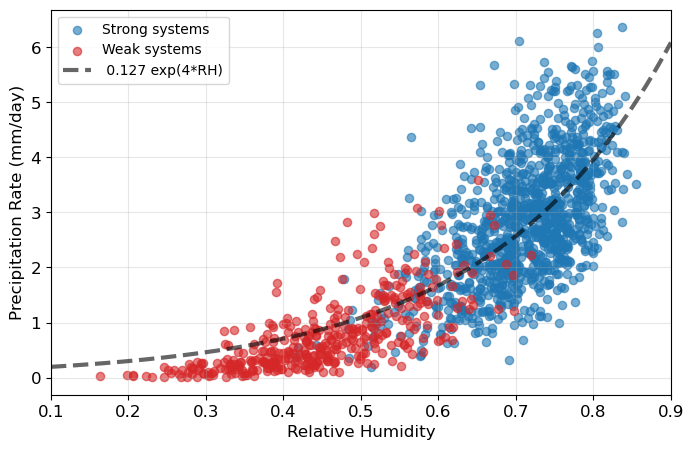}
        \caption{}
        \end{subfigure}
        \begin{subfigure}{0.4\textwidth}
        \includegraphics[width=\linewidth]{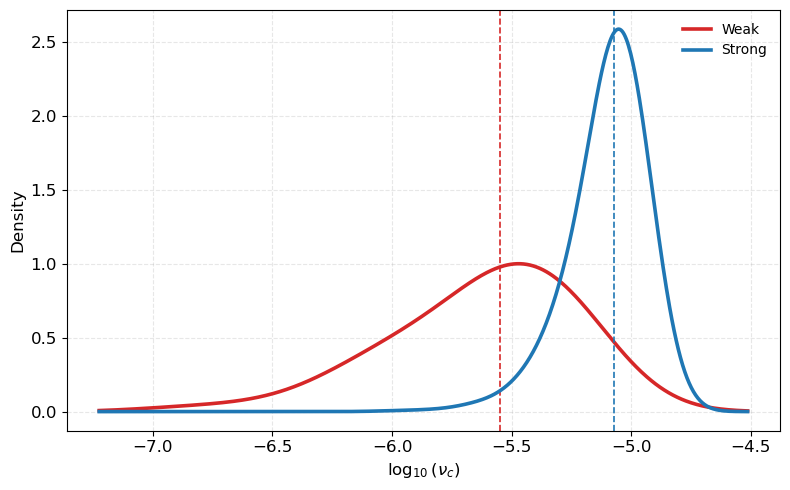}
      \caption{}
      \end{subfigure}
    \caption{(a) Precipitation rate against column relative humidity for stronger (blue) and weaker (red) systems, with systems from both hemispheres; (b) distribution of $\log_{10}\nu_c$, where $\nu_c = \tau_c^{-1}$ (s$^{-1}$), for stronger (blue) and weaker (red) systems. The dashed vertical lines in (b) mark the medians.}
    \label{fig25}
\end{figure}

\noindent Figure \ref{fig25} a shows the relationship between precipitation rate and RH, together with the RH ranges occupied by the two populations. The weaker systems preferentially occur in relatively dry environments, with RH generally below 60\%, whereas the stronger systems are embedded in moister environments, with RH typically between 60 and 85\%. Consistent with established empirical relationships, precipitation increases approximately exponentially with column RH, following $P = P_o\exp(a\times RH)$, where $P_0 = 0.127\, $mm\,day$^{-1}$ and $a = 4$ (with RH as a fraction) are obtained by fitting a single curve to the systems of both populations from both hemispheres, with each point representing the box-averaged values for one system at genesis. This nonlinear relationship implies that comparable changes in RH can produce substantially different precipitation responses depending on the background humidity: increases in RH within the drier range occupied by the weaker systems produce a smaller increase in precipitation than comparable increases within the moister range occupied by the stronger systems.

\noindent To quantify the sensitivity of precipitation to moisture anomalies, we linearise the precipitation–moisture relationship about the mean state \citep{jiang_2016, adames_2017,wolding_2020}. This gives,
\begin{equation}
P' \approx a\overline{P}
\frac{\langle q'\rangle}{\langle\overline{q_s}\rangle}
\approx \frac{\langle q'\rangle}{\tau_c}; 
\quad \tau_c = \frac{\langle\overline{q_s}\rangle}{a \overline{P}},
\label{precip}
\end{equation} 
where $\langle q'\rangle$ is the column-integrated moisture anomaly, $\langle\overline{q_s}\rangle$ is the mean column-integrated saturation specific humidity, and $\overline{P}$ is the mean precipitation rate. Because $\overline{P}$ increases exponentially with RH, Equation \ref{precip} implies that a given moisture anomaly produces a larger $P'$ for stronger systems as they occupy a higher RH background range. This linear relationship is analogous in form to the moisture relaxation used in Betts–Miller-type convective parameterisations, in which departures from a reference thermodynamic state are relaxed over a characteristic timescale \citep{betts_1986}. Here, the ``precipitation–moisture sensitivity" timescale, $\tau_c$, characterises the sensitivity of precipitation to a given moisture anomaly, with its inverse defined as $\nu_c=\tau_c^{-1}$. A smaller $\tau_c$ (larger $\nu_c$) indicates a stronger precipitation response to a given moisture perturbation, whereas a larger $\tau_c$ (smaller $\nu_c$) indicates a weaker response. 

\noindent The precipitation–moisture sensitivity timescale provides a measure of the precipitation response to a given moisture anomaly and may therefore influence the associated circulation response. Figure~\ref{fig25}b shows $\nu_c$ for the two populations, where it is evident that weaker systems exhibit smaller $\nu_c$, corresponding to larger timescales (median $\tau_c\approx3.7$ days), whereas the stronger systems have substantially larger $\nu_c$ (median $\tau_c\approx1.4$ days), indicating shorter timescales and a stronger precipitation response to moisture anomalies. Thus, the markedly different precipitation responses can be plausibly understood via distinct precipitation–moisture sensitivity timescales. 

\noindent It is important to note that this formulation provides a simplified, linear representation of the precipitation response to column moisture anomalies. Precipitation also depends on the thermodynamic structure of the atmospheric column, including lower-tropospheric temperature, boundary-layer enthalpy, and entrainment dilution \citep{ahmed_2018, ahmed_2020}. Such buoyancy-based frameworks are therefore better suited for quantifying the sensitivity of convection, particularly when temperature perturbations also play an important role in the evolution \citep{vargas_2023, mayta_2023}. The timescale diagnosed here should therefore be interpreted as an effective measure of the sensitivity of precipitation to column moisture anomalies, rather than the intrinsic time scale of convective adjustment. Moreover, the sensitivity derived from reanalysis may differ quantitatively from observations \citep{wolding_2022}.

\section{Discussion and Conclusions}

\noindent This study presents a systematic climatology of synoptic systems over the Indian Ocean during the Northeast Monsoon (NEM). Although these systems account for 50-60\% of the NEM seasonal rainfall over parts of southern India (Figure \ref{fig1}), their characteristics and variability have received far less attention than their Southwest Monsoon (SWM) counterparts. We show that NEM synoptic systems exhibit a characteristic seasonal migration in their genesis latitudes, shifting progressively southward and becoming increasingly meridionally confined as the season progresses. This migration and confinement closely follow the seasonal evolution of the background relative vorticity and, less closely, the column MSE field, including their equatorward and eastward shift observed in the NH, with genesis occurring preferentially in moist regions of enhanced cyclonic vorticity.

\noindent A key contribution of this study is the joint examination of moisture and vorticity on an equal footing, which reveals a natural separation of NEM synoptic disturbances into two populations with distinct dynamical characteristics: one that lies close to weak-temperature-gradient (WTG) balance,  indicating that its divergent circulation is slaved to moist thermodynamic adjustment, and another that is more consistent with rotationally constrained dry dynamics that is typically observed in midlatitudes. This observational classification provides a simple physical framework for understanding the diversity of synoptic disturbances during the NEM. Consistent with this dynamical distinction, the two populations exhibit markedly different vertical structures, moisture organisation, and precipitation characteristics. Stronger systems are vertically coherent vortices characterised by deep, vortex-centred moisture anomalies and organised, intense precipitation tightly coupled to the circulation. In contrast, weaker systems remain as vortices confined to the middle troposphere, with weak moistening that is displaced to the east and exhibiting light, scattered, precipitation.

\noindent This classification provides a different perspective on monsoonal synoptic disturbances. Classical composites of synoptic monsoonal low-pressure systems (LPSs) and monsoon onset vortices (MOVs) exhibit a double-vorticity maximum, with peaks in the lower and middle troposphere, together with a characteristic thermal structure comprising cold anomalies below 800 hPa and warm anomalies extending from the middle to the upper troposphere \citep{boos2015adiabatic, dhavale2025structure, hunt2016structure}. Mid-tropospheric systems (MTCs), by contrast, are characterised by a single vorticity maximum in the middle troposphere and cold anomalies below 600 hPa \citep{kushwaha_2020}. The circulation-based frameworks used to distinguish such types of systems essentially identify two canonical vertical structures: a mid-tropospheric mode and a deep lower-tropospheric mode. Our results suggest that, at least for wintertime systems, this vertical bimodality is embedded within a broader moisture–vorticity phase space. Our composites do not simply reproduce either canonical structure because our classification relies on the coupled moisture–vorticity state rather than only the level of maximum vorticity. By incorporating the thermodynamic dimension, principally moisture, this framework separates systems that, as shown here, differ in their degree of circulation–convection coupling, rather than merely their vorticity profile. Weak, relatively dry systems remain predominantly mid-tropospheric vortices throughout their lifecycle, whereas strong, moist systems transition from a mid-level precursor into a deep synoptic low. Specifically, the stronger population encompasses systems with either lower- or mid-tropospheric vorticity maxima (corresponding broadly to LPS/MOV-like and MTC-like systems) that share a tight coupling between circulation, moisture, and convection. In contrast, the weaker population remains largely decoupled from moist convective processes. These differences in coupling reflect in the precipitation characteristics of the two populations. The stronger systems produce approximately five times more rainfall per system and account for most of the heavy-rainfall tail, whereas weaker systems produce relatively little rainfall. The two populations also preferentially produce rainfall over different regions, broadly reflecting their different genesis locations. Given the substantial contribution of monsoon LPSs to hydrological disasters across South Asia \citep{suhas_2022}, these results suggest that disturbances characterised by stronger moisture–convection–circulation coupling may warrant particular attention when assessing NEM-related heavy rainfall and its associated hazards. 

\noindent The two populations also occupy distinct nondimensional regimes. Both have Froude numbers below unity, so gravity-wave communication is rapid relative to their propagation. The stronger systems lie close to WTG balance in which the divergent circulation is slaved to diabatic heating, with Rossby numbers exceeding unity and large modified Burger numbers ($Bu^*$). The weaker systems, with Rossby numbers below unity and $Bu^* \sim \mathcal{O}(1)$, instead sit closer to quasi-geostrophic scaling, where rotation and horizontal temperature gradients remain important. The stronger branch corresponds to stronger moisture–convection coupling, while the weaker branch shows a greater influence of planetary rotation. In addition, the two populations also exhibit contrasting thermodynamic responses, which we quantify using the precipitation moisture sensitivity timescale, $\tau_c$. This timescale represents the time in which precipitation relaxes column moisture anomalies. A small $\tau_c$ (observed for the stronger systems) indicates a more rapid precipitation response to moisture anomalies, whereas a larger $\tau_c$ (observed for the weaker systems) indicates weaker precipitation sensitivity and more persistent moisture anomalies. Thus, while $Ro$ characterises the rotational strength of the disturbances, $\tau_c$ provides a complementary measure of their thermodynamic response. Together, $Ro$ (and hence largely $Bu^*$) and $\tau_c$ measure and delineate the dynamical and thermodynamic characteristics of the two populations. A classification based solely on the level of maximum vorticity would not capture these distinctions, which the moisture–vorticity framework resolves by placing circulation and moisture on an equal footing.

\noindent We note that our analysis is subject to several limitations. First, the tracking algorithm identifies systems using a threshold applied to local vorticity maxima. Disturbances lacking a closed circulation, such as easterly waves or troughs, are generally not captured, despite their potential contribution to rainfall. Second, because systems are only identified once they exceed the prescribed vorticity threshold, the detected genesis time corresponds to when the disturbance first satisfies the tracking criteria rather than when it initially develops. Third, the estimation of precipitation associated with weaker systems is subject to uncertainty. While the box used for the stronger systems follows previous studies, the larger box adopted for the weaker systems was chosen heuristically,  motivated by the mean eastward displacement of the moisture anomalies, vertical velocity, and precipitation relative to the vortex centres in the composites. Because this box is larger, the area-averaged precipitation includes regions with little or no rainfall, which may underestimate the characteristic rainfall of the weaker systems. Finally, even where the composite anomalies are statistically significant, compositing inevitably masks event-to-event variability within each population. 

\noindent Although this study establishes a clear observational distinction between the two populations, what selects the two distinct populations in MSE-vorticity space remains unresolved. The present results point to a self-reinforcing process that separates a moist, strongly coupled branch from a drier, weakly coupled one. However, it is unclear from this analysis alone what determines whether a developing disturbance evolves into the stronger or weaker population, and how their contrasting moisture organisation and coupling between circulation and convection are maintained. A broader question is whether these two regimes represent preferred states along a continuous spectrum bridging moisture–convection coupling and rotational dynamics, analogous to the moisture–gravity wave continuum established for tropical disturbances \citep{adames2019scale}. That is, do these clusters in moisture–vorticity phase space represent distinct branches of a single dynamical continuum, or do they correspond to fundamentally distinct physical regimes? Distinguishing between these possibilities will require examining the processes governing transitions between the two populations, rather than relying solely on their composite characteristics.

\noindent Further, several hemispheric asymmetries highlighted here warrant further investigation: for example, why SH disturbances (especially the weaker ones) occur more frequently and exhibit stronger circulations than their NH counterparts, yet show comparable thermodynamic signatures, particularly in moisture. A particularly striking feature is that precipitation during the NEM is phased differently relative to the vortex than during the SWM: centered on the vortex with a northeast bias for the stronger systems and displaced east for the weaker ones, rather than to the southwest as in the SWM. In principle, the reversed background thermal gradients could shape this contrast, but the specific dynamics remain to be established. These questions motivate our future work, in which we examine the balances between moisture-convection coupling and rotational dynamics that govern the evolution and contrasting behaviour of the two populations of synoptic systems observed here.

\section*{Acknowledgements}
SJ thanks the Prime Minister's Research Fellowship for financial support of her PhD. SJ also thanks Pradeep Kushwaha for providing his tracking algorithm. JS acknowledges support from the Indo-Israel joint collaboration (DST/INT/ISR/P-40/2023). JS also acknowledges support from Science and Engineering Research Board (SERB), DST, via grant number CRG/2021/002441; and Ministry of Earth Sciences (MoES), via IITM/MM-III/2024/IND-10. 

\section*{Data Availability}
The data that support the findings of this study are available from the corresponding author upon reasonable request.

\section*{Conflict of Interest}
The authors have no conflict of interest to declare.

\bibliographystyle{plainnat}
\bibliography{ref.bib}

\end{document}